\documentclass[conference]{IEEEtran}
\IEEEoverridecommandlockouts
\usepackage{cite}
\usepackage{amsmath,amssymb}
\usepackage{graphicx}
\usepackage{booktabs}
\usepackage{textcomp}
\usepackage[hidelinks]{hyperref}

\newcommand{\uA}{\,\textmu A}
\newcommand{\dmed}{d_{\mathrm{med}}}

\begin{document}

\title{Graph-Aware Frequency Compensation in\\Ring-Oscillator Potts Machines}

\author{\IEEEauthorblockN{Joyce Berdkan, Zhiqiang Yi, and Weidong Cao}
\IEEEauthorblockA{Department of Electrical and Computer Engineering, The George Washington University, Washington, DC, USA\\
\{j.berdkan, zhiqiang.yi, weidong.cao\}@gwu.edu}}

\maketitle

\begin{abstract}
Oscillator-based Potts machines encode multistate optimization variables in discrete phases, but graph-dependent coupling can perturb oscillator frequencies and compromise both synchronization and solution quality. This work characterizes and compensates connectivity-induced detuning in a three-state ring-oscillator Potts machine. Transistor-level SKY130 simulations reveal that, in resistively coupled wheel graphs, the hub period decreases by approximately 2.16 percentage points per additional neighbor relative to the rim. Detuning is associated with two distinct failure modes: loss of injection-frequency lock and convergence to suboptimal cuts despite frequency locking. We derive a degree-based tail-bias correction from wheel-graph calibration and isolated-oscillator tuning sensitivity, then freeze its coefficient for unseen instances. With random initial phases, the correction improves optimal-solution counts from 0/20 to 19/20 on a held-out wheel, from 0/20 to 16/20 on a 12-node graph with adjacent hubs, and from 24/100 to 86/100 across five frustrated random graphs. On the held-out wheel, per-instance bias search achieves 20/20. Compensation is not universally effective: ramp-localized noise increases success on one residual, initialization-sensitive instance from 8/20 to 19/20. These results demonstrate the potential of graph-predicted bias assignment without per-instance node-bias search. Evaluation is limited to small unweighted graphs, typical-corner simulations, and ideal injection sources.
\end{abstract}


\section{Introduction}
Coupled oscillators offer a physics-inspired approach to combinatorial optimization by encoding candidate solutions in collective phase configurations. Subharmonic injection locking (SHIL) discretizes oscillator phases into binary states for Ising machines~\cite{wang2021}, with CMOS implementations integrating up to thousands of oscillators~\cite{moy2022,graber2024}. Higher-order SHIL extends this principle to multistate Potts machines~\cite{gonul2024}, enabling direct representation of problems such as Max-3-Cut without one-hot binary expansion.

A fundamental challenge is that the hardware implementing graph interactions also changes the oscillator dynamics. Coupling-dependent loads perturb oscillator frequencies, even in the absence of device mismatch. Prior work demonstrates bias compensation for capacitive loading~\cite{yun2026} and graph-specific adjustment of operating conditions~\cite{maher2024}, while frequency calibration and global injection-frequency selection have been employed in oscillator hardware~\cite{graber2024,bashar2020}. However, estimating individual detuning in a mutually coupled network is difficult because synchronization can mask frequency differences, and per-node measurement and iterative tuning introduce calibration overhead.

This work investigates whether graph connectivity, available before execution, can predict node-specific bias corrections. In a resistively coupled three-stage ring oscillator, increased degree accelerates the hub relative to the rim in the calibrated wheel graphs, opposite to the capacitive slowing in~\cite{yun2026}. Importantly, frequency lock is not sufficient for optimization: a network can remain locked while settling into an incorrect discrete phase configuration.

We develop a mapping-time, degree-based bias rule by combining the measured degree dependence of period detuning with isolated-oscillator tuning sensitivity. A single coefficient is calibrated on wheels W5--W9 and held fixed during evaluation on additional graphs. Global injection-frequency selection remains graph- and condition-specific; the method removes iterative node-bias search, not all calibration.

The contributions are threefold: (1)~characterization of connectivity-induced period detuning and its association with unlocked and locked-suboptimal failures; (2)~a frozen, degree-predicted bias rule evaluated on held-out wheel, adjacent-hub, and frustrated random graphs; and (3)~identification of residual initialization-dependent failures and evaluation of ramp-localized noise as a supplementary annealing mechanism. The results delineate where graph-aware compensation improves solution quality and where additional dynamics-aware interventions are needed.

\section{Background and Related Work}
\subsection{Potts Model and Max-3-Cut}
Let $G=(V,E)$ be an undirected graph with nonnegative edge weights $w_{ij}$. A $q$-state Potts variable $s_i\in\{0,\dots,q-1\}$ is assigned to each vertex. Using the antiferromagnetic same-state penalty convention, the energy is
\begin{equation}
H_p(\mathbf{s})=\sum_{(i,j)\in E} w_{ij}\,\delta(s_i,s_j).
\label{eq:potts}
\end{equation}
Here $\delta$ is the Kronecker delta, equal to one for identical states and zero otherwise; each edge is counted once. For $q=3$, the cut weight is
\begin{equation}
C_3(\mathbf{s})=\sum_{(i,j)\in E} w_{ij}\left[1-\delta(s_i,s_j)\right]=W-H_p(\mathbf{s}),
\label{eq:cut}
\end{equation}
where $W$ is the total edge weight. Minimizing $H_p$ is thus equivalent to maximizing $C_3$. In unweighted graphs, $w_{ij}=1$, and the maximum cut equals $|E|$ precisely when a proper three-coloring exists.

In an oscillator implementation, third-order SHIL establishes three nominal phase states $\theta_i\in\{0,2\pi/3,4\pi/3\}$~\cite{gonul2024}. On this discrete phase set,
\begin{equation}
\delta(s_i,s_j)=\frac{1+2\cos(\theta_i-\theta_j)}{3}.
\label{eq:cos}
\end{equation}
Consequently, minimizing a positive-weight cosine interaction on the ideal discrete phase set is equivalent to minimizing~\eqref{eq:potts}. This mathematical equivalence does not establish that the actual transistor-level interaction is purely sinusoidal or that its dynamics converge to a global optimum. Direct three-phase encoding represents a vertex with one oscillator, whereas three-bit one-hot encoding admits only three of eight local bit configurations and requires a constraint penalty~\cite{deprins2026}.

\subsection{Oscillator Machines and Frequency Compensation}
Oscillator Ising machines exploit SHIL near twice the fundamental frequency to establish binary phase states~\cite{wang2021}. Large CMOS implementations demonstrate integration feasibility~\cite{moy2022,graber2024}. Higher-order injection enables Potts operation: G\"on\"ul and Taskin~\cite{gonul2024} demonstrate multiphase CMOS ring-oscillator networks and a couple-first-then-inject sequence. Noise and time-varying injection strength have been used to promote exploration and escape from undesirable configurations~\cite{wang2021,avedillo2023,cheng2025}. We use ramp-localized noise as a supplement, rather than claiming a new annealing principle.

Frequency compensation is also established. Graber and Hofmann~\cite{graber2024} use on-chip startup calibration for oscillator frequency variation. Yun \emph{et al.}~\cite{yun2026} experimentally correct connectivity-dependent capacitive loading by gate-bias adjustment and outline automated frequency sensing. Bashar \emph{et al.}~\cite{bashar2020} select global injection frequency after measuring the coupled network. In contrast, our method predicts node biases from graph degree with a fixed calibrated coefficient, while retaining a separate global frequency-selection step.

\begin{figure*}[!t]
\centering
\includegraphics[width=\textwidth]{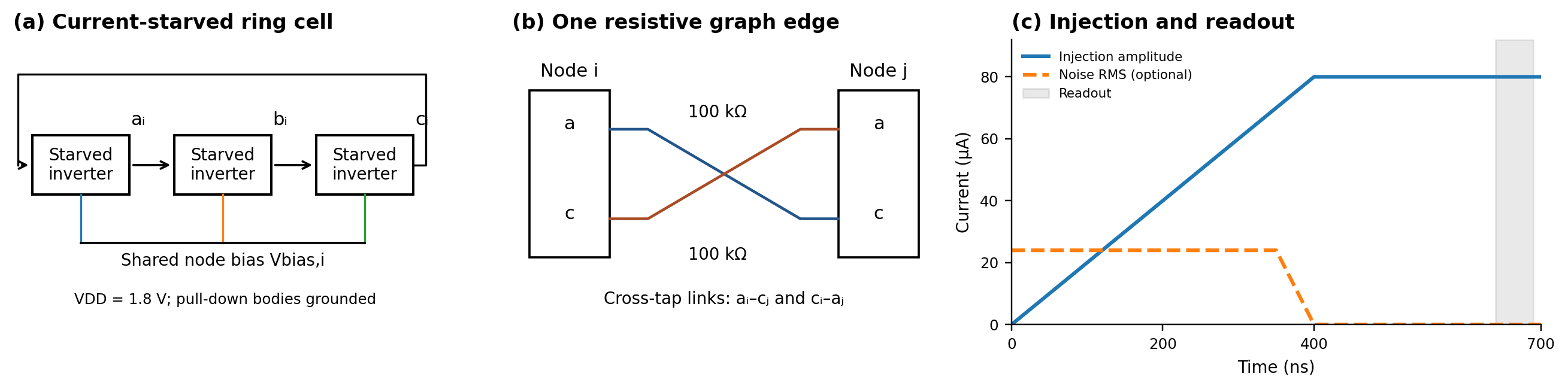}
\caption{Circuit and operating protocol. (a)~Node cell: three-stage current-starved ring oscillator with shared tail bias $V_{\mathrm{bias},i}$; all devices $W/L=2.1/0.15$\,\textmu m, two fingers, pull-down NMOS bodies grounded (variant~B). (b)~One graph edge: two 100-k$\Omega$ cross-tap resistors, $a_i\!\to\!c_j$ and $a_j\!\to\!c_i$. (c)~Protocol: coupling on from $t=0$; per-tap injection ramps to 80\uA{} by 400\,ns; optional 24-\textmu A rms noise fades out over 350--400\,ns; readout over 640--690\,ns. Injection sources are ideal behavioral currents.}
\label{fig:circuit}
\end{figure*}

\section{Graph-Aware Bias Compensation}
\subsection{Ring Oscillator and Coupling Network}
Each node is a three-stage current-starved ring oscillator (Fig.~\ref{fig:circuit}a), with three PMOS pull-ups, three NMOS pull-downs and three NMOS current-limiting devices. All devices use SKY130 1.8-V models with $W/L=2.1/0.15$\,\textmu m and two fingers; source/drain junction geometry is included. The three current-limiting gates share a node bias $V_{\mathrm{bias},i}$, nominally 1.10\,V. With grounded pull-down NMOS bodies (variant~B), at TT and 27\,\textdegree C the isolated period is 262.962\,ps (approximately 3.8\,GHz). Each undirected edge is implemented by two 100-k$\Omega$ resistors connecting $a_i$ to $c_j$ and $c_i$ to $a_j$, respectively (Fig.~\ref{fig:circuit}b), to provide the intended antiferromagnetic interaction. All evaluated instances are unweighted.

For comparison, variant~A ties each pull-down body to its source, requiring isolated p-wells. Grounding the bodies increases the isolated period from 253.455 to 262.962\,ps, changes the local bias sensitivity from 0.265 to 0.257\,\%/mV, and changes the coupling-only antiphase pair period shift from $-1.171\%$ to $-1.212\%$. Variant~B is used throughout unless noted.

\subsection{Injection and Operating Protocol}
Three-state operation uses ideal sinusoidal current sources at $3f_0$, applied in phase to all three taps of every node. For each graph and bias condition, $f_0$ is set to the reciprocal of the median node period from a separate 300-ns coupling-only simulation, discarding the first 100\,ns. This reference is recomputed for each condition. Coupling is present from $t=0$; the per-tap injection amplitude ramps linearly from zero to 80\uA{} over 400\,ns and is held until 700\,ns. Isolated-node and coupled-pair periods are estimated in separate 300-ns transients from the 100th to the 400th rising crossing at 0.9\,V.

\subsection{Characterizing Degree-Induced Detuning}
\begin{figure}[!t]
\centering
\includegraphics[width=\columnwidth]{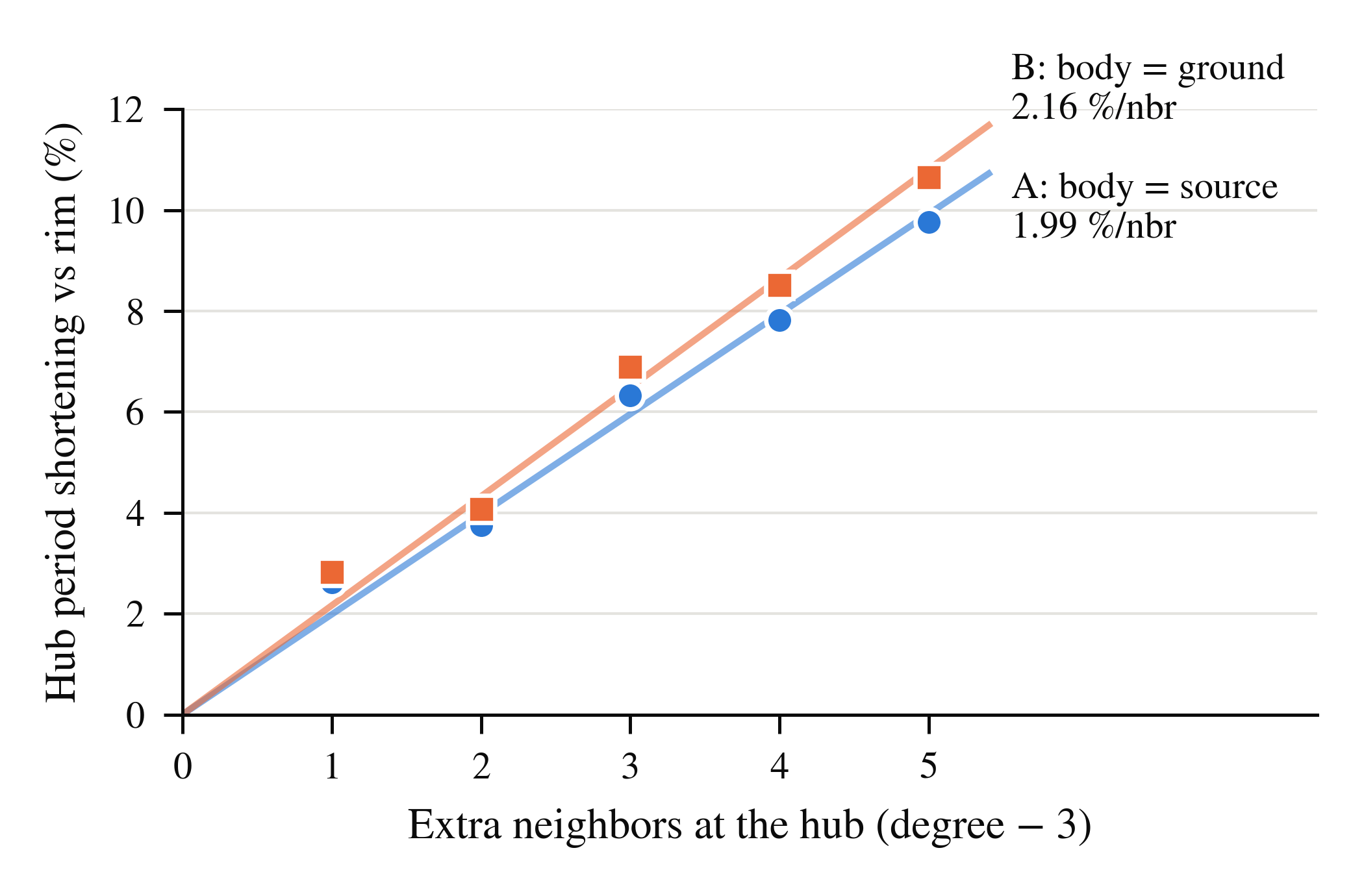}
\caption{Hub period shortening in coupling-only W5--W9 relative to degree-three rim nodes. Origin-constrained fits yield 1.99 and 2.16 percentage points per additional neighbor for variants~A and~B, respectively.}
\label{fig:detune}
\end{figure}

Wheel graphs W$n$ with $n$ vertices provide a controlled calibration family: every rim node has degree three, while the hub degree varies from four to eight for W5--W9. With injection disabled, define the signed relative hub period detuning as
\begin{equation}
\delta_T\,(\%)=100\times\frac{T_{\mathrm{hub}}-\bar{T}_{\mathrm{rim}}}{\bar{T}_{\mathrm{rim}}},
\label{eq:detune}
\end{equation}
where $\bar{T}_{\mathrm{rim}}$ is the mean rim-node period. Negative detuning denotes a faster hub. The measured values for W5--W9 are $-2.83\%$, $-4.08\%$, $-6.89\%$, $-8.52\%$, and $-10.65\%$, respectively. A least-squares fit constrained through the origin gives
\begin{equation}
\delta_T\,(\%)\approx-2.163\,(d_{\mathrm{hub}}-3).
\label{eq:fit}
\end{equation}
The slope for variant~A is $-1.99$ percentage points per additional neighbor (Fig.~\ref{fig:detune}). In this circuit, resistive cross-tap currents may modify transition timing, accelerating the more connected hub; this interpretation is plausible but is not established by the degree sweep alone. The sign and magnitude should not be generalized to other coupling circuits.

\subsection{Predictive Bias Assignment}
A first-order correction follows by balancing the fitted degree-induced period shift against the local period sensitivity to bias. The isolated oscillator around 1.10\,V has a period sensitivity magnitude of 0.2567\,\%/mV, with lower bias increasing the period. Dividing the fitted magnitude 2.163\% per neighbor by this sensitivity yields 8.43\,mV per neighbor. We therefore assign
\begin{equation}
V_{\mathrm{bias},i}=1.10\,\mathrm{V}-(8.43\,\mathrm{mV})\,(d_i-\dmed),
\label{eq:rule}
\end{equation}
where $d_i$ is node degree and $\dmed$ is the median degree of the mapped graph. The rule reduces bias for higher-degree nodes and increases it for lower-degree nodes; equal-degree nodes receive equal settings. Its coefficient is frozen after W5--W9 calibration. Variant~A yields about 7.5\,mV per neighbor (1.99\%/0.265\,\%/mV), motivating circuit-specific recalibration. The low-degree correction is an extrapolation: calibration includes only degree-three rim nodes and higher-degree hubs. All evaluated graphs have median degree three, so transfer to other median degrees remains untested.

\subsection{Supplementary Ramp-Localized Noise}
To explore phase configurations that remain suboptimal after compensation, optional Gaussian current noise is added to primary tap $a_i$. Samples are generated every 25\,ps and linearly interpolated, scaled by $\sqrt{3/2}$ to obtain the specified RMS amplitude. Noise remains at full amplitude until 350\,ns and fades linearly to zero by 400\,ns. A 24-\textmu A RMS amplitude is selected from a preliminary 16/24/32-\textmu A sweep (Section~\ref{sec:noise}). Noise streams use recorded seeds.

\section{Evaluation Methodology}
\subsection{Graph Instances and Calibration Split}
Table~\ref{tab:graphs} summarizes the benchmark suite: wheels W5--W10, a hand-constructed 12-node adjacent-hub graph G12, and five frustrated random graphs R1--R5. W5--W9 are used for degree-rule calibration; W5 has no optimization trials. W10, G12 and R1--R5 are held out from degree-rule fitting. Random graphs are generated with a fixed random seed (2027): a uniformly random labeled spanning tree from a Pr\"ufer sequence, plus uniformly random extra edges until $|E|=\mathrm{round}(1.8N)$, with $N$ cycling through 10, 11 and 12. A graph is accepted on structure alone, never on simulation outcome, if it is simple with every degree between two and eight, satisfies $d_{\max}-\dmed\ge 3$, and is not three-colorable (exact Max-3-Cut below $|E|$). R1--R5 are the first five accepted graphs (22 draws), and all are reported. An earlier batch generated with seed 2026 was evaluated on variant~A with a preliminary coefficient (7.33\,mV per neighbor), narrow starts, and 32-\textmu A noise; compensation raised its aggregate success from 32/100 to 80/100 but left one graph at 0/20. It is not pooled with R1--R5 because the cell, coefficient, initialization, and noise level differ. Edge lists are available from the authors on request.

\begin{table}[!t]
\centering
\caption{Benchmark Graph Properties and Degree-Rule Bias Assignments}
\label{tab:graphs}
\setlength{\tabcolsep}{3.2pt}
\begin{tabular}{@{}llccccc@{}}
\toprule
Graph & Role & $N$ & $|E|$ & Degree & Opt.\ cut & Lower/raise \\
\midrule
W5  & calibration only & 5  & 8  & 3--4 & 8  & 1/0 \\
W6  & calibration      & 6  & 10 & 3--5 & 9  & 1/0 \\
W7  & calibration      & 7  & 12 & 3--6 & 12 & 1/0 \\
W8  & calibration      & 8  & 14 & 3--7 & 13 & 1/0 \\
W9  & calibration      & 9  & 16 & 3--8 & 16 & 1/0 \\
W10 & held out: wheel  & 10 & 18 & 3--9 & 17 & 1/0 \\
G12 & held out: hubs   & 12 & 23 & 2--7 & 22 & 5/1 \\
R1  & held out: random & 10 & 18 & 2--7 & 17 & 4/1 \\
R2  & held out: random & 11 & 20 & 2--6 & 19 & 5/3 \\
R3  & held out: random & 12 & 22 & 2--6 & 21 & 5/2 \\
R4  & held out: random & 10 & 18 & 2--7 & 17 & 4/1 \\
R5  & held out: random & 11 & 20 & 2--6 & 19 & 5/3 \\
\bottomrule
\multicolumn{7}{@{}p{0.95\columnwidth}@{}}{\footnotesize All graphs have median degree $\dmed=3$. Lower/raise: number of nodes whose bias the rule lowers or raises.}
\end{tabular}
\end{table}

\subsection{Simulation Settings and Baselines}
Simulations use ngspice-46 (SPARSE 1.3), SKY130A TT models at 27\,\textdegree C, trapezoidal integration and default tolerances. Network transients use \texttt{.tran 5p 700n} without an explicit maximum step. Single-node and pair simulations use a 1-ps maximum step. Repeating ten compensated W8 trials with a 1-ps maximum step changes one success to cut 12 (10/10 to 9/10); this establishes trajectory sensitivity, not numerical convergence of success rates.

Three conditions are evaluated using 20 paired random-phase trials per graph where available: uncompensated, frozen degree rule, and rule plus noise. Per-instance bias search is an additional baseline on W8 and W10. The secant procedure targets the median coupling-only period, adjusts nodes detuned by more than 0.5\%, begins with a 30-mV correcting probe, caps steps at 150\,mV, and terminates after four iterations or bias changes below 0.1\,mV. When a node mutually locks, its bias is extrapolated from unlocked points.

As a netlist-generation check, W8 was independently redrawn in xschem using the same oscillator cell and stimuli. Three seeds in each of the uncompensated, compensated and compensated-plus-noise arms reproduced the original lock outcomes and cut values (12, 13 and 13, respectively). This validates cell instantiation and topology for those runs, not the stimulus model itself.

\subsection{Initialization, Readout and Scoring}
The wide ensemble initializes each node using a uniformly sampled phase on an isolated oscillator limit cycle recorded at 1\textdegree{} resolution. All three tap voltages are initialized consistently. Run-index seeds are shared across conditions, independently of noise seeds. The preliminary noise-amplitude sweep instead uses narrow primary-tap perturbations around 0.9\,V ($\pm$10--50\,\textmu V); these starts are not used to estimate wide-ensemble success rates.

Relative phases are extracted from 0.9-V rising crossings during 640--690\,ns using node~0 as reference. Circular means are computed over 12-ns sliding windows with 6-ns stride. Each node is classified to the nearest of 0\textdegree, 120\textdegree{} and 240\textdegree{} if within 30\textdegree. Windows with any unassigned node are discarded; the modal cut among valid windows is reported. A run with no valid window is unresolved and unsuccessful.

A node satisfies the frequency-lock criterion when its mean period differs from $T_0=1/f_0=3T_{\mathrm{inj}}$ by at most 0.05\%; every node must satisfy it for a run to count as locked. Success requires both frequency locking and an optimal decoded cut. Exact optima are obtained by enumerating assignments with node~0 fixed to one color. We distinguish overall success, frequency-lock rate and conditional success among locked runs. Reported uncertainty uses 95\% Wilson intervals~\cite{wilson1927}; unpaired comparisons use two-sided Fisher exact tests~\cite{fisher1922}, and paired comparisons on the same initial phases use exact McNemar tests~\cite{mcnemar1947}.

\section{Evaluation Results}
\subsection{Detuning Produces Distinct Failure Regimes}
At 80-\textmu A injection, uncompensated W10 loses hub frequency lock in all 20 trials, with approximately 9.9\% mean-period deviation from target. In contrast, all 20 W8 trials satisfy the frequency-lock criterion yet converge to cut 12 rather than the optimum 13. This distinction shows that restoring mean-frequency lock alone is not a sufficient design objective.

\begin{figure}[!t]
\centering
\includegraphics[width=\columnwidth]{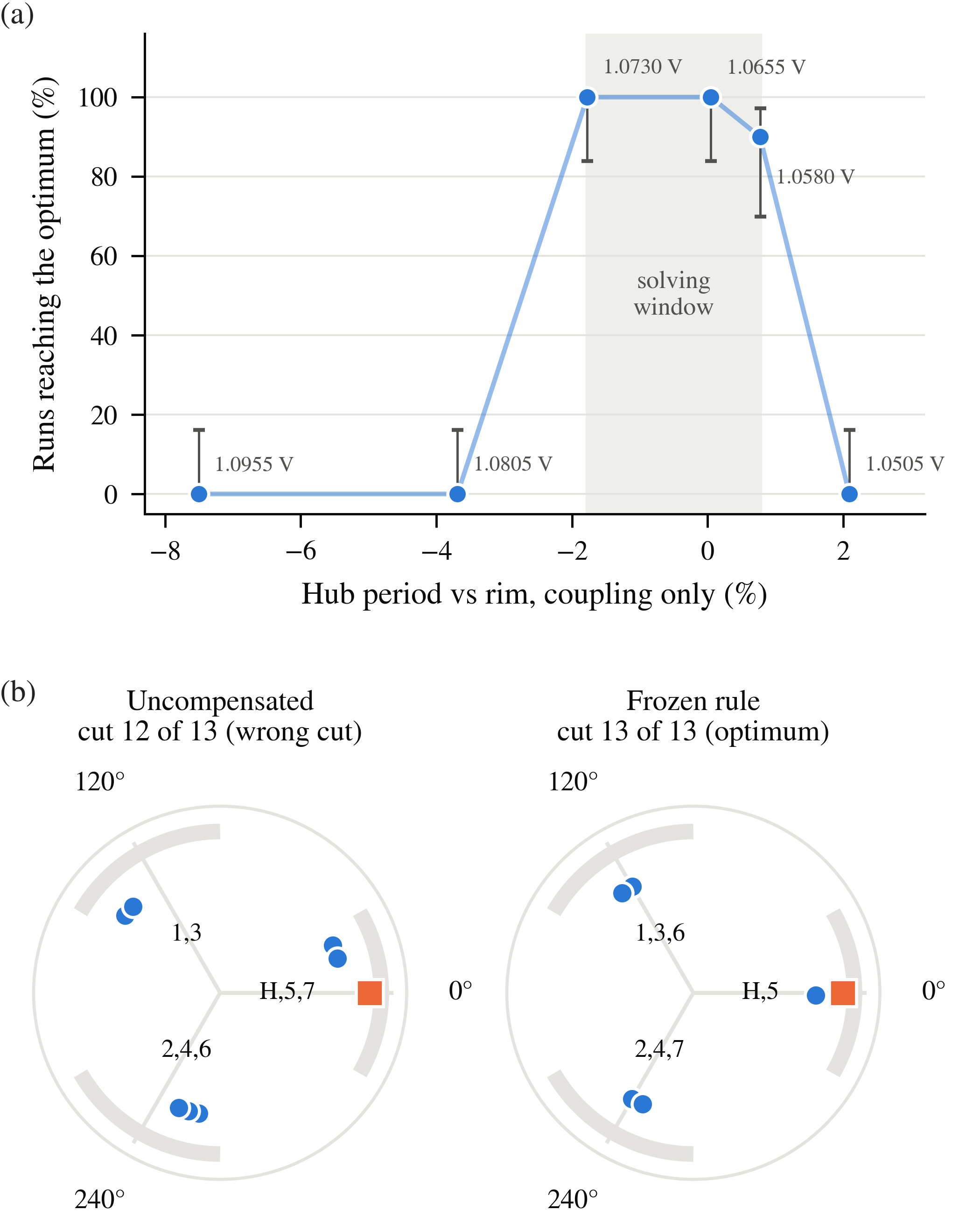}
\caption{(a)~W8 optimal-solution rate versus coupling-only hub detuning, with 95\% Wilson intervals; each point represents 20 trials. The shaded region spans sampled biases with at least 18 successes. (b)~Representative decoded phase configurations (seed~0), before and after degree-based bias compensation.}
\label{fig:dose}
\end{figure}

\begin{figure}[!t]
\centering
\includegraphics[width=\columnwidth]{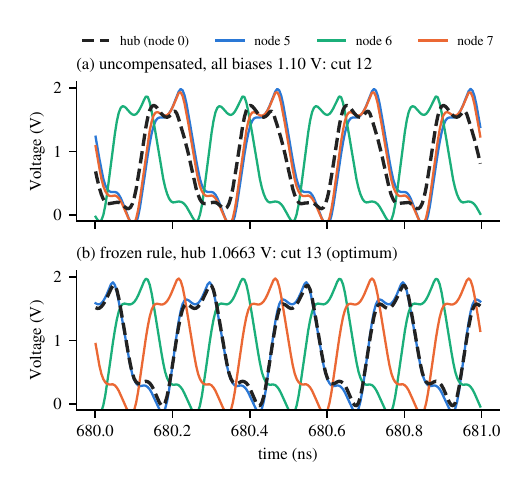}
\caption{Representative W8 primary-tap waveforms (seed~0; 680--681\,ns). (a)~Uncompensated: hub shares a phase slot with nodes 5 and 7, yielding cut 12. (b)~Degree rule: hub shares its slot only with node~5, yielding the optimum cut 13. Ideal injection sources allow excursions beyond the supply rails.}
\label{fig:waves}
\end{figure}

For W8 seed~0, rim nodes 5 and 7 occupy the hub's decoded phase state, lagging it by 23\textdegree{} and 16\textdegree, respectively. All rim nodes lag their classified phase states by 10--23\textdegree{} relative to the hub (mean approximately 17\textdegree); after compensation they lie within 6\textdegree. The rim-state populations change from 2/2/3 to 1/3/3 and cut size increases from 12 to 13 (Figs.~\ref{fig:dose}b and~\ref{fig:waves}). This phase offset is consistent with detuning-dependent injection-lock phase shifts~\cite{adler1946}, but a single seed does not establish causation.

W6 and W7 succeed in all uncompensated trials despite approximately 4--7\% coupling-only detuning. W9 loses lock in six trials, while all remaining 14 achieve the optimum. These observations preclude a universal degree or detuning threshold for optimization failure.

\subsection{Bias-Sweep Evidence and Wheel-Graph Performance}
We sweep W8 hub bias from 1.0505 to 1.0955\,V, evaluating 20 random initial phases per setting. Fig.~\ref{fig:dose}a shows 20/20, 20/20 and 18/20 successes at three sampled detunings between approximately $-1.8\%$ and $+0.8\%$, whereas sampled detunings of $-7.50\%$, $-3.69\%$ and $+2.09\%$ yield 0/20. All unsuccessful runs remain frequency-locked and converge to the same suboptimal cut. These results support detuning as a contributor to W8's locked failure and bracket, rather than precisely establish, an asymmetric success region.

\begin{table}[!t]
\centering
\caption{Wheel-Graph Performance (20 Random-Phase Trials per Condition)}
\label{tab:wheels}
\setlength{\tabcolsep}{2.6pt}
\begin{tabular}{@{}lccccc@{}}
\toprule
Wheel & $d_{\mathrm{hub}}$ & Uncomp.\ $\delta_T$ & Uncomp. & Rule (bias) & Search (bias) \\
\midrule
W6  & 5 & $-4.08\%$  & 20/20 & 20/20 (1.0831\,V) & --- \\
W7  & 6 & $-6.89\%$  & 20/20 & 20/20 (1.0747\,V) & --- \\
W8  & 7 & $-8.52\%$  & 0/20  & 20/20 (1.0663\,V) & 20/20 (1.0655\,V)$^{*}$ \\
W9  & 8 & $-10.65\%$ & 14/20 & 16/20 (1.0579\,V) & --- \\
W10 & 9 & ---        & 0/20  & 19/20 (1.0494\,V) & 20/20 (1.0467\,V) \\
\bottomrule
\multicolumn{6}{@{}p{0.97\columnwidth}@{}}{\footnotesize $^{*}$W8 search result is the 1.0655-V point of the bias sweep in Fig.~\ref{fig:dose}(a). W10 is excluded from degree-rule fitting. All uncompensated W8 failures are frequency-locked; six W9 and all W10 uncompensated trials fail the frequency-lock criterion.}
\end{tabular}
\end{table}

Table~\ref{tab:wheels} shows that the frozen rule preserves W6/W7 success, improves W8 from 0/20 to 20/20 within the calibration family, and improves held-out W10 from 0/20 to 19/20. W9 improves only from 14/20 to 16/20: all lock failures are removed, but four runs converge to cut 14 rather than the optimum 16. Thus, lock recovery and solution recovery remain distinct.

The predicted W8 and W10 hub biases differ from the per-instance searched values by approximately 0.8 and 2.7\,mV, respectively; the latter search is uncertain by about $\pm$2\,mV because the rim pulls the hub period. Effective loaded-hub bias sensitivities are approximately 0.21 and 0.22\,\%/mV, below the isolated value of 0.257\,\%/mV. This is consistent with under-correction from an isolated-cell sensitivity. Compensated coupling-only period spreads $(\max-\min)/\mathrm{median}$ are 0.06--0.10\% for W8 and 0.23--0.26\% for W10; mutual locking can mask individual detuning. W10's 19/20 versus 20/20 results indicate similar observed performance on this graph, not statistical equivalence.

\subsection{Transfer Beyond Wheel Graphs}
G12 has two adjacent degree-seven hubs, providing a test beyond the single-hub calibration topology. Compensation improves its success from 0/20 to 16/20. Across five held-out frustrated random graphs, the aggregate success rises from 24/100 to 86/100: R1 improves from 1/20 to 19/20, R3 from 3/20 to 20/20, R4 from 7/20 to 20/20, and R5 from 0/20 to 19/20 (two-sided Fisher exact tests, $p\le1.3\times10^{-5}$ each). All uncompensated and compensated trials on these five graphs satisfy the frequency-lock criterion, so improvement reflects decoded solution quality within the locked regime. These results demonstrate transfer to the tested graphs, not a population-level success rate.

R2 is the exception: success changes from 13/20 to 8/20 with compensation (exact paired McNemar $p=0.23$). Its $K_4$ core includes both degree-six nodes, and every optimum leaves one core edge uncut. The same assigned biases produce optimal cut 19 or suboptimal cut 18 from different initial phases. This identifies an initialization-sensitive residual failure, but does not establish that adjacent hubs or a specific energy barrier cause it.

\begin{figure}[!t]
\centering
\includegraphics[width=\columnwidth]{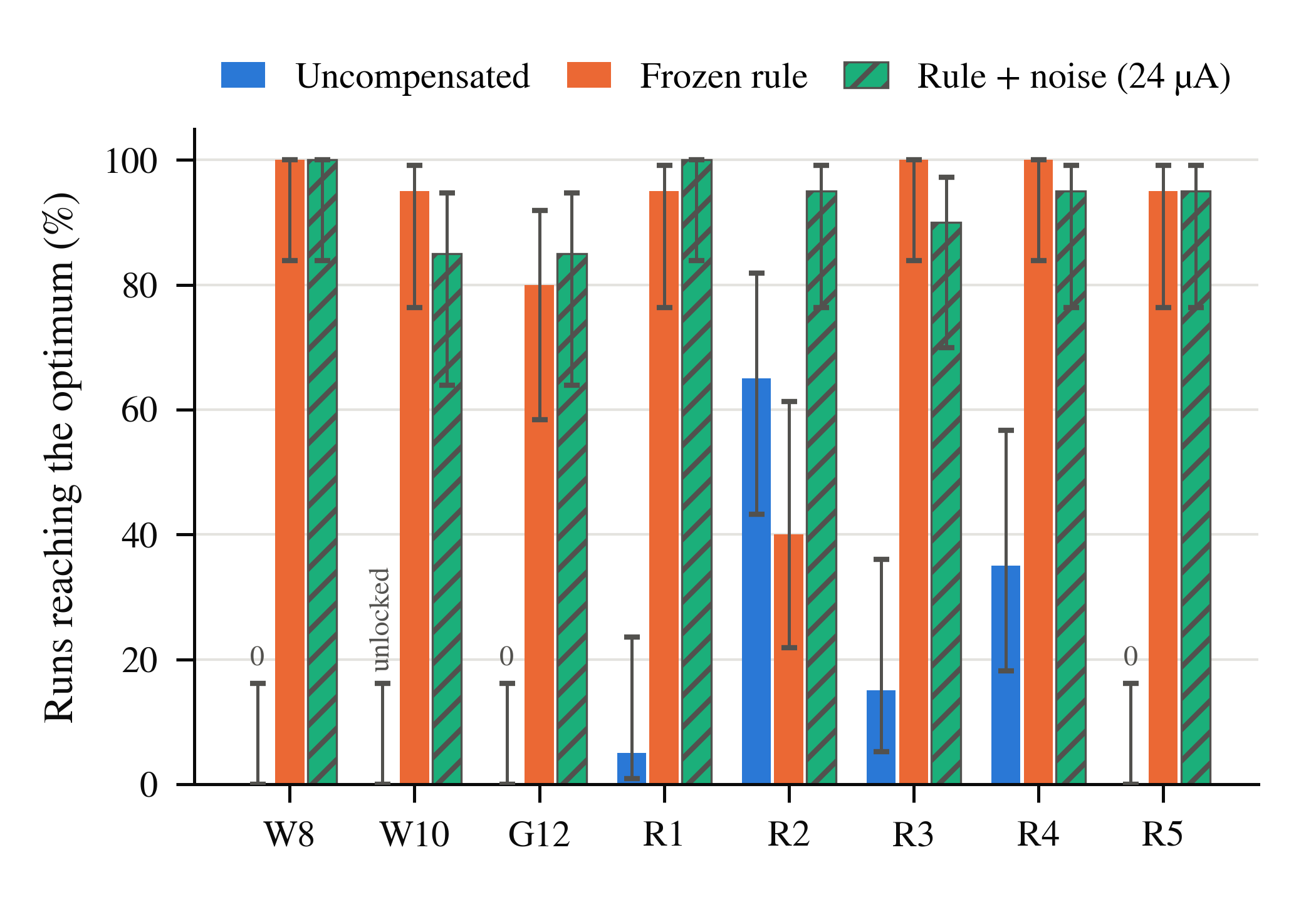}
\caption{Optimal-solution rates before compensation, after the frozen degree rule, and with supplementary ramp-localized noise. Each bar represents 20 random-phase trials with 95\% Wilson intervals. W8 is in the degree-rule calibration family; W10, G12 and R1--R5 are held out from degree-rule fitting. R2 and R5 informed noise-level selection.}
\label{fig:success}
\end{figure}

\subsection{Noise-Assisted Recovery of Residual Failures}
\label{sec:noise}
A preliminary narrow-start sweep uses 16, 24 and 32\,\textmu A RMS noise with the degree rule. R2 achieves 8/10, 10/10 and 10/10, respectively; R5 achieves 9/10, 8/10 and 6/10, compared with 10/10 under compensation alone. We select 24\,\textmu A as a compromise, not a globally optimized value. R2 and R5 are therefore not held out with respect to noise-amplitude selection.

In the wide-phase evaluation (Fig.~\ref{fig:success}), adding 24-\textmu A noise improves R2 from 8/20 to 19/20: 11 initially unsuccessful seeds become optimal and none are degraded (exact paired McNemar $p\approx0.001$). Other changes are small: W8 20$\to$20, W10 19$\to$17, G12 16$\to$17, R1 19$\to$20, R3 20$\to$18, R4 20$\to$19 and R5 19$\to$19. Across random graphs, success rises from 86/100 to 95/100, dominated by R2; the other four random graphs decline from 78/80 to 76/80. All 160 noise-assisted trials across these eight graphs satisfy the frequency-lock criterion. Noise is thus a supplementary, instance-dependent intervention, not a universal improvement.

\subsection{Initialization Sensitivity}
Narrow-start uncompensated random-graph trials yield 10/50 successes for each cell variant, although on different instances. For R3, the uncompensated result changes from 10/10 with narrow starts to 3/20 with wide starts. This illustrates the importance of sampling the phase ensemble consistently and cautions against interpreting repeated narrow-start trajectories as independent evidence of robust optimization.

\section{Discussion and Limitations}
The central advance is a graph-predicted bias assignment that transfers beyond its calibration family, rather than frequency compensation itself. A programmable graph supplies degrees before solving, and nodes of equal degree can share a bias setting in a future hardware implementation. However, the evaluation retains per-instance, per-condition global injection-frequency measurement and has not quantified total calibration time, bias-generator cost or energy overhead.

The degree-only approximation neglects neighbor identities, phase-dependent interactions, and loaded-node tuning sensitivity. Wheel calibration does not include nodes below median degree, and all evaluated graphs share median degree three. The observed discrepancies for W8 and W10 and the residual failures on G12 and R2 motivate future calibration over diverse degree distributions and neighborhood structures. Weighted graphs and $q>3$ are not evaluated.

The simulation evidence is limited to small graphs, ideal resistors, ideal behavioral injection, TT process conditions and 27\,\textdegree C, without mismatch or extracted parasitics. In W8, post-ramp voltages reach 0.19\,V above the 1.8-V supply and 0.17\,V below ground; a physical injection circuit may alter the locking range and dynamics. The 0.05\% mean-period criterion over 50\,ns permits approximately 35\textdegree{} of cumulative drift at a 250-ps period. Two representative W8 runs show drift below 0.01\textdegree, but no ensemble-wide phase-lock verification is provided. Furthermore, numerical step-size sensitivity and 20 trials per condition limit the precision of success estimates. The benchmark split and noise selection must be interpreted separately; more graphs and matched trials are needed for stronger statistical claims.

\section{Conclusion}
Graph-dependent coupling-induced detuning can compromise both frequency synchronization and optimization quality in a three-state ring-oscillator Potts machine. SKY130 transistor-level simulations on wheel graphs show approximately 2.16 percentage points of hub period shortening per additional neighbor. A fixed degree-to-bias coefficient calibrated on wheels improves held-out W10 from 0/20 to 19/20, G12 from 0/20 to 16/20, and five frustrated random graphs from 24/100 to 86/100, without iterative node-bias search on those instances. Residual initialization-dependent failures demonstrate that frequency compensation alone is insufficient; supplementary ramp-localized noise improves R2 from 8/20 to 19/20. These simulation results motivate graph-aware bias assignment as a hardware mapping strategy, with broader calibration, transistor-level injection and physical robustness validation as essential next steps.

\end{document}